\documentclass[a4paper,11pt,twocolumn]{extarticle}
\newcommand{\RunningTitle}{PeptAI architecture for human-directed peptide research}
\usepackage{authblk}
\usepackage[utf8]{inputenc}
\usepackage[T1]{fontenc}
\usepackage[english]{babel}
\usepackage{amsmath,amssymb}
\usepackage{XCharter}
\usepackage[xcharter,bigdelims,vvarbb]{newtxmath}
\usepackage[scaled=1.1]{zlmtt}
\usepackage{microtype}
\usepackage[left=2.2cm,right=2.2cm,top=3cm,bottom=3cm,headheight=40pt,headsep=20pt,a4paper]{geometry}
\usepackage{xcolor,graphicx,booktabs,tabularx,array,longtable}
\usepackage{caption}
\usepackage{fvextra}
\usepackage{fancyhdr,changepage}
\usepackage[explicit]{titlesec}
\usepackage{tikz}
\usetikzlibrary{arrows.meta,positioning}
\usepackage{xurl}
\usepackage[authoryear,sort&compress,round]{natbib}
\usepackage[colorlinks=true,allcolors=blue]{hyperref}

\newcommand{\footerfont}{\color{black}\normalfont\fontsize{8}{10}\selectfont}
\let\DefaultHeadRule\headrule
\let\DefaultFootRule\footrule
\renewcommand{\headrule}{\color{gray}\DefaultHeadRule}
\renewcommand{\footrule}{\textcolor{gray}{\DefaultFootRule}}
\fancypagestyle{firststyle}{%
  \fancyhf{}%
  \fancyhead[R]{\footerfont \BuildDate}%
  \fancyfoot[R]{\footerfont \thepage}%
}

\newcommand{\headingfont}{\color{black}\bfseries\fontsize{13}{14}\selectfont}
\titleformat{\section}{\large\bfseries\headingfont}{\thesection.}{0.5em}{#1}[]
\titleformat{name=\section,numberless}{\large\bfseries\headingfont}{}{0em}{#1}[]
\titleformat{\subsection}{\bfseries}{\thesubsection.}{0.5em}{#1}[]
\titleformat{\subsubsection}{\bfseries\itshape}{\thesubsubsection.}{0.5em}{#1}[]
\titlespacing*{\section}{0pc}{3ex plus4pt minus3pt}{5pt}
\titlespacing*{\subsection}{0pc}{2.5ex plus3pt minus2pt}{2pt}
\titlespacing*{\subsubsection}{0pc}{2ex plus2.5pt minus1.5pt}{2pt}

\DeclareCaptionLabelSeparator{pipe}{ $\vert$ }
\newcommand{\titlefont}{\color{black}\normalfont\bfseries\fontsize{21}{23}\selectfont}
\newcommand{\absfont}{\bfseries\linespread{1.2}\fontsize{10}{12}\selectfont}
\newcommand{\keywordsfont}{\itshape\linespread{1.2}\fontsize{11}{12}\selectfont}
\renewenvironment{abstract}{\par\begingroup\absfont\noindent\ignorespaces}{\par\endgroup}
\makeatletter
\renewcommand{\maketitle}{%
  {\leftskip=0pt \rightskip=0pt \parfillskip=0pt plus 1fil\relax
   \titlefont \@title\par}%
  \vskip11pt
  {\centering\parbox{.73\linewidth}{\centering\@author\par}\par}%
  \vskip15pt
}
\makeatother

\AtBeginDocument{\raggedbottom}
\newcolumntype{Y}{>{\raggedright\arraybackslash}X}
\newcolumntype{P}[1]{>{\raggedright\arraybackslash}p{#1}}

\newcommand{\doi}[1]{doi: \href{https://doi.org/#1}{\nolinkurl{#1}}}

\newcommand{\BuildDate}{December 4, 2026}
\title{PeptAI, an agent architecture for human-directed peptide research}
\author[1]{Rafael~Rolli}
\author[1]{Corey~Howe}
\author[1]{Phillip~Lee}
\author[1]{Vladimir~Demidov}
\author[1]{Kevin~Noessler}
\author[1]{Martin~Karlsson}
\author[1]{Lukas~Weidener}
\affil[1]{Molecule AG, Neuhausen am Rheinfall, Switzerland}
\date{December 4, 2026}
\hypersetup{
  pdftitle={PeptAI, an agent architecture for human-directed peptide research},
  pdfauthor={Rafael Rolli, Corey Howe, Phillip Lee, Vladimir Demidov, Kevin Noessler, Martin Karlsson, Lukas Weidener}
}
\begin{document}
\twocolumn[{
\maketitle
\begin{abstract}
We introduce PeptAI, an architecture for human-directed peptide research. A coordinating agent assigns questions to receptor-specific agents, and the scientific lead decides which experiments to commission. Molecule's Onchain Labs platform links each project account on the Base blockchain to an off-chain data room that keeps versioned research documents. In the first campaign, we selected four peptides for testing at two laboratories. The scientific lead set aside a proposed test of an orexin receptor model after a second agent found that a simple sequence rule could pass the test without using the receptor structure. Neither orexin candidate produced detectable activation of human orexin receptor~2 at concentrations up to 10~$\mu$M. A predicted off-target effect prompted us to test both kisspeptin analogues at their intended receptor (KISS1R) and at neuropeptide FF receptor~1 (NPFFR1). Both activated KISS1R with EC$_{50}$ values of 11~nM and fitted maximal responses of 98\% and 90\% of the kisspeptin-10 reference response. Their fitted EC$_{50}$ values at NPFFR1 were about 380 times those at KISS1R, so the flagged analogue met its prespecified requirement for more than 50-fold functional selectivity. Plasma half-life remains unmeasured. The experimental brief filed in the project data room identified all six ordered peptide--assay pairs, whereas matching by laboratory study number alone added four unrequested pairs. In this campaign, PeptAI supported decisions about what to test and preserved the context needed to interpret the results across laboratories. Independent comparisons are needed to determine whether PeptAI helps teams choose more informative experiments or reconstruct past decisions more accurately.
\end{abstract}
\vskip1em
{\keywordsfont Keywords: Scientific agents, peptide research, human--AI collaboration, scientific workflows, provenance, Onchain Labs\par}
\vskip20pt
}]
\thispagestyle{firststyle}
\section{Introduction}

Peptide hormones help regulate bone turnover, appetite and blood glucose. Several peptide analogues have therapeutic uses. In postmenopausal women with osteoporosis, treatment with a fragment of parathyroid hormone reduced the incidence of new vertebral fractures \citep{neer2001}. The glucagon-like peptide-1 (GLP-1) analogue semaglutide improved glycaemic control in adults with type 2 diabetes \citep{sorli2017}. In a separate trial, it reduced body weight in adults with overweight or obesity who did not have diabetes \citep{wilding2021}. Developing semaglutide required investigators to compare the concentration of each analogue needed to activate the receptor, its binding to albumin and how long exposure lasted \citep{lau2015}. Early in peptide discovery, choosing which of these properties to measure next can matter as much as choosing which molecule to make.

We developed PeptAI to help scientists decide which peptide candidates to test and which properties to measure \citep{launch}. A coordinating software agent assigns a research question to an agent that specializes in one receptor. That agent compares candidate peptides with known ligands, uses computational tools and proposes studies for review. The scientific lead decides which calculations to authorize and which experiments to commission from an external laboratory \citep{workshop}. Molecule's Onchain Labs (OCL) platform links each project account to a data room where authorized users can file and retrieve versions of research documents \citep{lee2026,lee2026onchainlabs}. These records matter when one group designs a peptide, a second makes it and a third tests it. A scientist interpreting the result needs to know which chemical form the laboratory received and why that candidate was sent for that particular test.

The first PeptAI campaign focused on two receptors. The kisspeptin receptor (KISS1R) helps regulate reproductive hormone signalling in humans \citep{deroux2003}. Evidence for the role of orexin receptor 2 (OX2R) in sleep regulation comes from dogs, in which mutations in the receptor gene cause narcolepsy \citep{lin1999}. We ordered two peptide candidates for each receptor. A computational screen flagged one kisspeptin analogue for possible activity at neuropeptide FF receptor~1 (NPFFR1), prompting us to order an assay at that receptor as well. In the orexin programme, one candidate had failed a predicted stability check, and molecular dynamics calculations had been deferred for both candidates.

The two programmes illustrate how PeptAI can inform a decision to stop a proposed calculation or to commission an additional assay. We also evaluated the laboratory results against the criteria set before testing and asked whether the purchase and study numbers preserved the intended assay for each peptide.

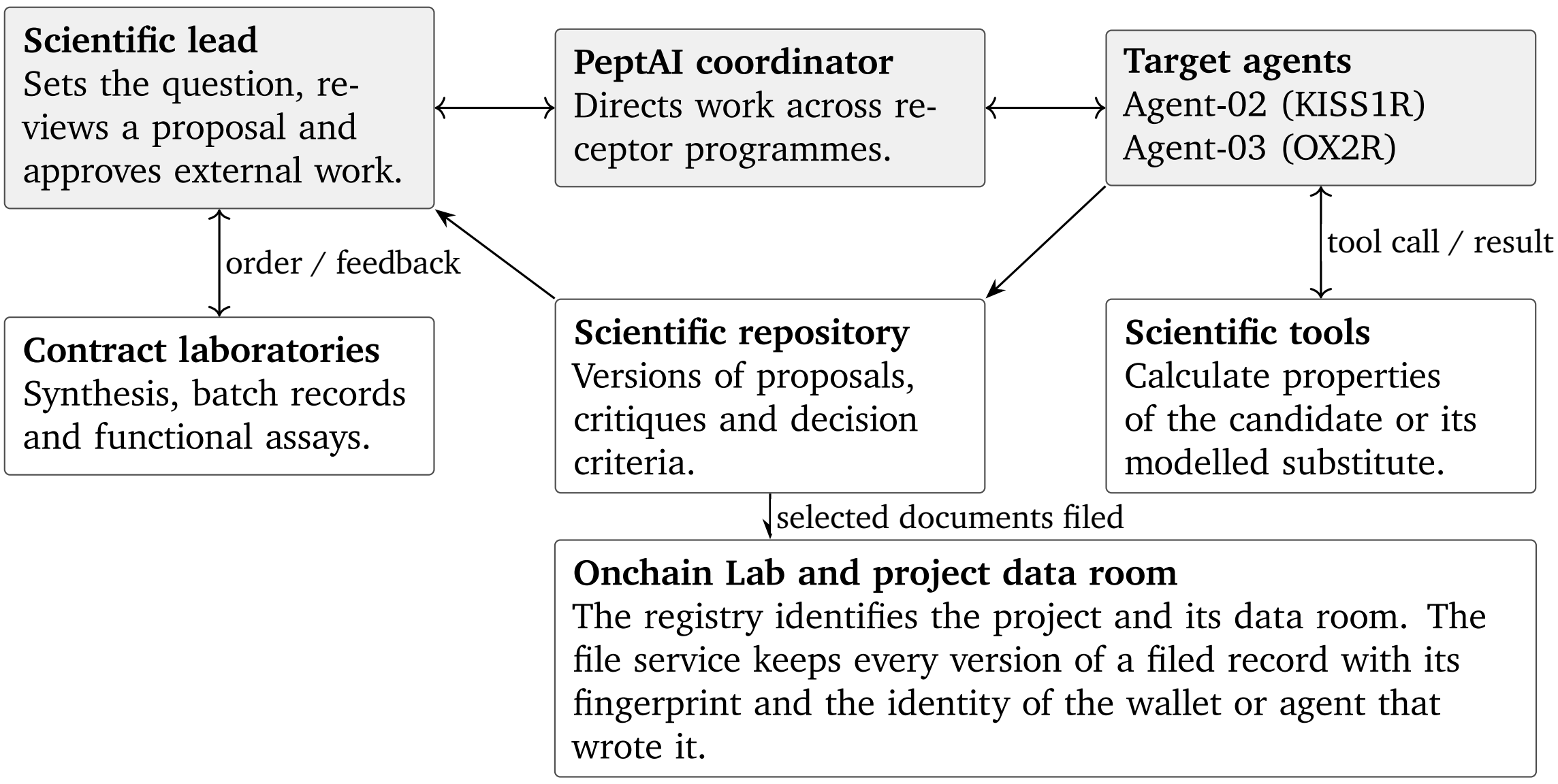
\begin{figure*}[t]
\centering
\begin{tikzpicture}[x=1cm,y=1cm,font=\small,
  component/.style={draw=black!70,rounded corners=1.5pt,inner sep=5pt,align=left,text width=3.82cm,minimum height=1.35cm},
  participant/.style={component,fill=black!6},
  flow/.style={-{Stealth[length=2mm]},semithick},
  tag/.style={font=\footnotesize,fill=white,inner sep=1.4pt}]
\node[participant] (lead) at (0,0) {\textbf{Scientific lead}\\Sets the question, reviews a proposal and approves external work.};
\node[participant] (head) at (5.35,0) {\textbf{PeptAI coordinator}\\Directs work across receptor programmes.};
\node[participant] (agents) at (10.7,0) {\textbf{Target agents}\\Agent-02 (KISS1R)\\Agent-03 (OX2R)};
\node[component] (cro) at (0,-2.8) {\textbf{Contract laboratories}\\Synthesis, batch records and functional assays.};
\node[component] (working) at (5.35,-2.8) {\textbf{Scientific repository}\\Versions of proposals, critiques and decision criteria.};
\node[component] (tools) at (10.7,-2.8) {\textbf{Scientific tools}\\Calculate properties of the candidate or its modelled substitute.};
\node[component,text width=9.18cm,minimum height=1.13cm] (room) at (8.025,-5.35) {\textbf{Onchain Lab and project data room}\\The registry identifies the project and its data room. The file service keeps every version of a filed record with its fingerprint and the identity of the wallet or agent that wrote it.};
\draw[flow,<->] (lead.east) -- (head.west);
\draw[flow,<->] (head.east) -- (agents.west);
\draw[flow,<->] (lead.south) -- node[tag,right]{order / feedback} (cro.north);
\draw[flow,<->] (agents.south) -- node[tag,right]{tool call / result} (tools.north);
\draw[flow] (working.north west) -- (lead.south east);
\draw[flow] (agents.south west) -- (working.north east);
\draw[flow] (working.south) -- node[tag,right]{selected documents filed} (working.south |- room.north);
\end{tikzpicture}
\caption{How PeptAI connects a receptor question to a laboratory experiment. The coordinator assigns questions to the receptor agents, whose proposals go to the scientific lead for a decision on which experiments to commission. The laboratory can report a problem with the sample before it returns an assay result. The scientific repository holds the proposals and reviews. The project files selected documents in its data room.}
\label{fig:architecture}
\end{figure*}

\section{Scientific and technical background}

\subsection{How scientific agents act on a proposal}

An agent can select a tool in response to an observation and use its output to choose a subsequent action, as demonstrated in ReAct \citep{ref02}. Some scientific agents can act directly on laboratory equipment. The robot scientist of \citet{king2004} selected and conducted yeast experiments to discriminate among hypotheses. The mobile chemist of \citet{burger2020} used measurements from one batch of photocatalyst experiments to select later batches. Coscientist used language-model planning to operate chemical equipment \citep{ref04}. In our first campaign, agents proposed experiments and our scientific lead decided what to order. The lead could revise a proposal, adapt it to a service the provider offered, or withhold the order.

Agent teams also differ in how they divide the scientific work. Co-Scientist assigns the generation, review and ranking of proposals to agents with different roles \citep{ref08}. In the Virtual Lab, agents developed designs with feedback from a scientist, and researchers later tested the designs for binding \citep{ref03}. PeptAI assigns an agent to a receptor across successive proposals. When the task changes from scoring a model to specifying a measurement, the receptor programme keeps its reference ligands, candidate history and decision criteria. Two programmes can therefore share a tool or laboratory and still judge their candidates by different criteria.

\subsection{What a receptor programme can infer from a prediction}

A structural model can suggest how a peptide fits into a receptor's binding pocket. The developers of AlphaFold~3 compared predicted molecular complexes with experimentally determined structures \citep{ref25}. For G protein-coupled receptors (GPCRs), \citet{ref27} tested whether predicted structures and scores distinguished known peptide partners from decoys. \citet{ref28} found less accurate peptide placement for complexes deposited after the models' training cutoffs. Agreement with a familiar reference structure can therefore reflect information available during training. A further question is what a peptide does once it binds. \citet{ref31} tested selected designs experimentally and identified different modes of functional activity.

Both PeptAI programmes needed that distinction between binding and receptor activation. Loss-of-function mutations link KISS1R to reproductive endocrine signalling in humans \citep{deroux2003}. A KISS1R agonist also elicited a gonadotropin response in women \citep{ref53}. A known KISS1R ligand can also activate neuropeptide FF receptors \citep{ref43}. Activation of KISS1R alone therefore leaves open whether a candidate also activates a second receptor. In the orexin system, disruption of the OX2R gene causes narcolepsy in a canine model \citep{lin1999}. Orexin-B binds to the active form of OX2R \citep{ref37}. The antagonist EMPA also binds with high affinity and blocks activation \citep{ref54}. Structures of activated KISS1R \citep{ref35} and OX2R \citep{ref37} provide reference points for modelling. To establish agonism, the laboratory must measure a cellular response and interpret it in light of the receptor, its coupling to the signal being measured and the reference agonist \citep{ref44}.

\subsection{Connecting a calculation to a laboratory record}

Several research tools already record how a result was obtained. Pegasus describes dependencies between computational tasks \citep{ref11}. Workflow Run RO-Crate records the inputs, software and outputs of a run \citep{ref15}. Whole Tale pairs a computational account with the environment needed to reproduce it \citep{ref12}. For laboratory work, Aquarium links samples to operations and technician instructions \citep{vrana2021}. The Investigation--Study--Assay (ISA) model traces material through an experiment to its assays and data files \citep{johnson2021}. In PeptAI, a calculation can lead a scientist to commission an assay from a laboratory that assigns its own study number. Interpreting the result requires linking that number to the candidate and the question that prompted the order.

\section{Architecture}

\subsection{From a scientific brief to a reviewable proposal}

PeptAI calls the coordinating agent its head agent and the receptor specialists its target agents (Figure~\ref{fig:architecture}). Agent-02 is responsible for KISS1R and Agent-03 for OX2R. The published design also assigns an agent to the GLP-1 receptor, although this campaign included no GLP-1 receptor candidate \citep{biopeptai}. Each target agent starts with a brief that identifies the question, the comparison compounds and the candidate. When the software cannot represent every modification, the brief needs two descriptions of the peptide. One specifies the compound for synthesis and the other identifies the form used in the model.

In PeptAI, agents can use different language models, share working memory, schedule jobs and receive scientific instructions through messages \citep[video description, ``Architecture'']{berlintalk}. The tools available for structure prediction, scoring and molecular dynamics include AlphaFold, Boltz-2, PRODIGY and LiteFold \citep{biopeptai}. The campaign records link each candidate to its screening assessments, although the entries for individual tool calls and software versions are incomplete. We kept dated proposals and critiques in the scientific repository so the lead could review a specific revision. We filed records in the OCL data room, which keeps each version and its fingerprint.

\subsection{From a screening result to an experimental question}

Before screening candidates, each receptor programme assembles a set of compounds for comparison. PeptAI calls this reference stage G0. The KISS1R comparison panel included two closely related peptides with measured agonist activity, as well as a constructed negative control, a substitute for a reference compound and one compound whose activity was uncertain. The OX2R programme included agonists, weak or inactive variants and an antagonist. These comparisons help the scientist interpret a candidate's score. They are too limited to estimate how often the screen will classify new candidates correctly (Appendix~\ref{app:models}).

PeptAI calls the subsequent screening steps gates \citep{biopeptai}. Gates G1--G8 cover structure and its sampling, predicted binding pose and affinity, molecular dynamics, stability, material properties and selectivity. In the campaign plan, G9 called for an experimental measurement. To interpret a gate result, the scientific lead needs to know which molecular form was assessed. For instance, an \emph{inherited} result carries over a calculation made on a parent compound or a substitute that the software could represent. A \emph{deferred} calculation has yet to run. The lead can authorize a test after a candidate fails a gate if the experiment will answer the question raised by that failure.

\subsection{Scientific approval, procurement and filing}

Once the lead approves a laboratory experiment, the brief tells the provider which material to test, how to handle it and which response to measure. In the first campaign a single purchase order covered synthesis and testing. We paid for the laboratory work by bank transfer. We also tested a different payment route on 4 November, in a proof of concept of Molecule's agent budget path involving SubSeq computational services. A wallet with spending restrictions made two transfers of one USDC token each. Neither receipt identified a SubSeq job, so the purpose of the second transfer remains uncertain. The scientific brief remained the source for what the laboratory was asked to do.

OCL links a project's account on the Base blockchain to a data room stored outside the blockchain. The account is tied to a token \citep{windle2023}. Its data-room link persists when control changes hands \citep{lee2026onchainlabs}. A smart contract, the AccessResolver, records which wallet may act in each Lab, its role, any expiry date and whether the permission was granted to an agent. The Agent Connect service can limit an agent to permissions that both its authorization and its wallet allow. The first campaign files predated that service. The software filed them using a service credential and could accept an author address supplied by the caller. Molecule changed this in September 2026, and the platform now derives the author of every data room write from the authenticated caller and records it as a \texttt{did:ethr} identifier that the client cannot set. A later manual deposit recorded the authenticated project wallet. To attribute a document filed before that change, a reader therefore needs to know how it was filed as well as whose address appears in its record.

OCL stores file versions on Kamu \citep[Section~10]{lee2026onchainlabs}. Open Data Fabric records the history of a dataset in a chain in which each new metadata block contains a hash of the preceding block \citep{odfspec}. For each version of a PeptAI file, the service supplies a SHA3-256 digest of the stored bytes. For an encrypted file those bytes are the ciphertext, so the digest lets a reader check whether two copies contain the same encrypted bytes. A separate SHA-256 field supplied by the client refers to the original bytes. Section~\ref{sec:records} describes how we checked the stored digests for three encrypted files. These checks establish the integrity of a file's contents. To establish who issued a certificate, which version a scientist approved or whether a laboratory received it, a reader also needs a record of that action.
\section{Campaign methods}

\subsection{Campaign records and study dates}\label{sec:records}

Our first combined order for peptide synthesis and receptor testing covered four candidates, two receptor programmes and three receptor assays across two provider studies. The analysis included all four candidates. For the analysis of decisions, we selected four episodes that called for scientific judgment. These concerned a discrepancy in a supplier's quotation, a proposed computational study, a sample preparation problem at Cerep and a request for batch certificates at DiscoverX. This selection allowed us to examine the basis for each decision \citep{runeson2009}. These four cases do not establish how often similar events occur across PeptAI campaigns.

The decision record of 19 November 2026 documents candidate selection, screening assessments, assay choices and the criteria for interpreting the results. We matched each peptide's programme name to its supplier code, certificate number and provider study number. We used an index of 49 provider messages to distinguish requests, dispatches and acknowledgments of receipt.

To identify the project filings, we examined production file metadata and Base records through block 61,627,781 on 24 November. We interpreted the access permissions against two software revisions, the access contract, AccessResolver (revision \texttt{1db4b66}, deployed on Base mainnet at \nolinkurl{0x89a14Be8f7824d4775053Edad0f2fA2d6767b72B}), and the Agent Connect service (revision \texttt{ecdbc18}, backend release 13.2.1). Deployment records showed that the first files in the project account called Lab~65 were filed using version 1.0.13 of the file service, before the 30 October release of Agent Connect. We distinguished the number of files from the number of versions filed. For three encrypted files, we computed the digest of the stored bytes and matched it to the recorded value. That check did not establish the contents of the unencrypted documents or who issued them.

Cerep tested activity at the two intended receptors between 19 and 25 November and reported the results on 26 November in version~1 of its final report \citep{cerep2026}. DiscoverX reported the NPFFR1 results for both kisspeptin analogues in its study report dated 2 December \citep{discoverx2026}.

\subsection{Candidates, endpoints and decision rules}

For KISS1R, we compared two modified kisspeptin-10 analogues, C1-01 and C1-02. For OX2R, we compared a designed parent peptide, OX2R-004, with a variant, OX2R-004-S1. Because the variant differed from the parent in several chemical features, the assay comparison could not isolate the effect of any one modification. The folding software also had to use an unmodified peptide as a proxy for the variant because it could not represent all the modifications.

The campaign plan specified numerical criteria for each receptor measurement (revision \texttt{210b823}, 22 July, Table~\ref{tab:criteria}). Potency was expressed as EC$_{50}$, the concentration that gives half of a compound's fitted response range. The fitted maximal response, $E_{\max}$, was expressed as a percentage of the response to a reference agonist. The plan specified cyclic adenosine monophosphate (cAMP) as the OX2R readout. We retained the planned numerical thresholds when we ordered a calcium mobilization assay. Before either laboratory reported results, we had specified how to calculate C1-02 selectivity and when an OX2R result would trigger a return to design. Cerep measured each concentration twice in the same assay. Its report gives neither a count of independent biological replicates nor confidence intervals for the fitted values. The appendix identifies the materials and assays and gives the concentration--response data.

\begin{table*}[t]
\centering\small
\caption{Decision criteria for each receptor assay. The last column also identifies the plasma stability measurement required for advancement.}
\label{tab:criteria}
\begin{tabularx}{\textwidth}{@{}P{.20\textwidth}P{.31\textwidth}Y@{}}
\toprule
Programme and question & Measurement and reference & Decision rule\\
\midrule
KISS1R activity, both analogues & Cerep, calcium mobilization. Reference agonist, kisspeptin-10. & EC$_{50}<100$ nM and $E_{\max}\geq80\%$ of reference. Advancement also required a plasma half-life above 30 min. The order did not include a plasma stability assay.\\
\addlinespace
NPFFR1 off-target activity, both kisspeptin analogues & DiscoverX, cAMP response at human NPFFR1. Reference agonist, human RFRP-3. & C1-02 required an EC$_{50}$ at NPFFR1 more than 50 times its EC$_{50}$ at KISS1R. C1-01 had no numerical selectivity threshold.\\
\addlinespace
OX2R activity, parent and variant & Cerep, calcium mobilization. Reference agonist, orexin-B. & EC$_{50}<1\,\mu$M and $E_{\max}>50\%$ of reference. We would assess each candidate separately and return to design if neither qualified.\\
\bottomrule
\end{tabularx}
\end{table*}

\subsection{How we reconstructed decisions and assay assignments}

For each episode we asked what had been proposed, what evidence the reviewer had, who acted on it and what the next record confirmed. For example, a message acknowledging payment confirmation helps date an exchange. Establishing when the money reached the recipient requires a bank record. Likewise, a laboratory can mark a study active before returning a measurement.

We tested whether the purchase number or a provider's study number identified the assay ordered for each peptide. For each of the six requested candidate--endpoint pairs, we recorded which provider study covered it and which purchase it belonged to. If the link between a candidate and its endpoint is lost, joining the two lists can introduce combinations absent from the original records \citep{rissanen1977}. We reconstructed the assignments three ways. First, we paired every candidate in the purchase with every endpoint in the purchase. Second, we made the same pairings within each provider study. Third, we used the candidate and endpoint together, as specified in the order. We counted a pair as extra whenever the reconstruction included a test we had never requested.

A separate analysis asked whether the work ordered could answer each scientific question in Table~\ref{tab:criteria}. For each candidate we counted a criterion as covered if the order included every measurement needed to evaluate it. Potency and maximal response counted separately because each had a threshold. C1-02 selectivity counted once and required results from two receptors. Returning the orexin programme to design was a decision about the pair, so it did not count as a candidate-level criterion. Coverage describes what a complete set of interpretable results could establish.

\section{Results from the first campaign}

\subsection{Review changed the synthesis order and the choice of computation}\label{sec:reviews}

Before we ordered peptide synthesis, an automated check compared the two sequences in the supplier's quotation with the proposed designs. When the check flagged an extra arginine in one quoted sequence, we sent the supplier the intended sequence and salt form and ordered the corrected peptide (late May).

For OX2R, the decision was whether a proposed calculation could test how well a structural score distinguished active peptides from negative controls (proposal \texttt{f05514e}, 22 July). A second agent found that the score and the choice of negative controls both depended on the same peptide positions (review \texttt{e87d59b}, 23 July). A rule that read only those positions could therefore pass the test without modelling the receptor. The reviewer asked for different controls. It also questioned whether the computing service could use a specified structural template, then withdrew that objection after checking the service. We ran small exploratory calculations, but the scientific lead set the full scoring study aside because its controls could not test the contribution of the receptor model. The cellular assay tested whether either synthesized peptide activated OX2R.

\subsection{Screening exceptions shaped the assay brief}

The selectivity screen flagged C1-02 for possible activity at NPFFR1 as well as at its intended receptor, KISS1R (Table~\ref{tab:gates}). Even a strong response at KISS1R would leave that question open. We therefore requested an NPFFR1 assay for both kisspeptin analogues, although only C1-02 had to meet a numerical selectivity threshold. Published experiments with kisspeptin ligands had already given us a reason to consider NPFF receptors \citep{ref43}. The screening flag and the published evidence both supported the assay choice. The campaign design does not isolate the contribution of the flag.

\begin{table*}[t]
\centering\small
\caption{Candidate assessments in the campaign decision record of 19 November. A pass records the programme's computational assessment. An inherited result refers to a calculation on the parent or a proxy. G9 is marked pending because the laboratories had yet to report when these decisions were recorded. Table~\ref{tab:assay-outcomes} gives the measured outcomes.}
\label{tab:gates}
\begin{tabularx}{\textwidth}{@{}P{.25\textwidth}Y Y Y Y@{}}
\toprule
Gate & C1-01 & C1-02 & OX2R-004 & OX2R-004-S1\\
\midrule
G1--G2 structure and sampling & Pass & Pass & Pass & Inherited\\
G3 pose & Pass & Pass & Provisional & Inherited\\
G4 predicted affinity & Pass & Pass & Pass & Inherited\\
G5 dynamics & Conditional, one replicate & Pass, five replicates & Deferred & Deferred\\
G6 predicted stability & Conditional & Conditional & Failed & Conditional\\
G7a solubility & Handling contradicted prediction & Handling contradicted prediction & Reported pass & Reported pass\\
G7b aggregation & Conditional pass & Conditional pass & Pass & Pass\\
G7c immunogenicity & Pass & Pass & Pass & Pass\\
G8 selectivity and safety & Off-target flag & Failed at NPFFR1 & Recorded as inapplicable & Subtype concern\\
G9 functional measurement & Pending & Pending & Pending & Pending\\
\bottomrule
\end{tabularx}
\end{table*}

For the orexin parent peptide, OX2R-004, the predicted binding pose was provisional and the predicted stability check failed. The variant inherited early structural assessments, and we had deferred molecular dynamics calculations for both candidates. The scientific lead considered a binding assay that used an isolated soluble part of the receptor. Because the isolated fragment lacked the binding pocket within the membrane, the lead selected a cellular assay that could measure OX2R activation by the synthesized peptides. Binding poses, stability and activity at orexin receptor~1 (OX1R) remained untested.

\subsection{Which candidate did each laboratory agree to test?}

\begin{figure*}[t]
\centering
\begin{tikzpicture}[x=1cm,y=1cm,font=\small,
 box/.style={draw=black!55,rounded corners=1.6pt,align=left,inner xsep=7pt,inner ysep=5pt},
 programme/.style={box,text width=3.45cm,fill=black!5},
 endpoint/.style={box,text width=3.65cm},
 study/.style={box,text width=3.55cm,fill=black!5},
 flow/.style={-{Stealth[length=2mm]},semithick,draw=black!75}]
\node[font=\bfseries\small,anchor=west] at (-1.98,2.62) {Programme and candidates};
\node[font=\bfseries\small,anchor=west] at (3.3,2.62) {Requested measurement};
\node[font=\bfseries\small,anchor=west] at (8.85,2.62) {Provider study};
\node[programme] (k) at (0,1.12) {\textbf{Kisspeptin receptor}\\C1-01 and C1-02};
\node[programme] (o) at (0,-1.02) {\textbf{Orexin receptor 2}\\OX2R-004\\OX2R-004-S1};
\node[endpoint] (n) at (5.4,1.68) {\textbf{NPFFR1}\\Off-target activity};
\node[endpoint] (kc) at (5.4,.32) {\textbf{KISS1R}\\Calcium response};
\node[endpoint] (oc) at (5.4,-1.02) {\textbf{OX2R}\\Calcium response};
\node[study] (dx) at (10.9,1.68) {\textbf{DiscoverX}\\US073-0039536};
\node[study] (ce) at (10.9,-.35) {\textbf{Cerep}\\FR095-0058300};
\draw[flow] (k.east) -- (n.west);
\draw[flow] (k.east) -- (kc.west);
\draw[flow] (o.east) -- (oc.west);
\draw[flow] (n.east) -- (dx.west);
\draw[flow] (kc.east) -- (ce.west);
\draw[flow] (oc.east) -- (ce.west);
\end{tikzpicture}
\caption{Assays ordered for the four peptides at Cerep and DiscoverX. An arrow from a programme to an assay means that both peptides in that programme were submitted for that assay. Cerep grouped the two on-target assays under one study number. DiscoverX assigned a separate number to the off-target test for the two kisspeptin analogues.}
\label{fig:study}
\end{figure*}
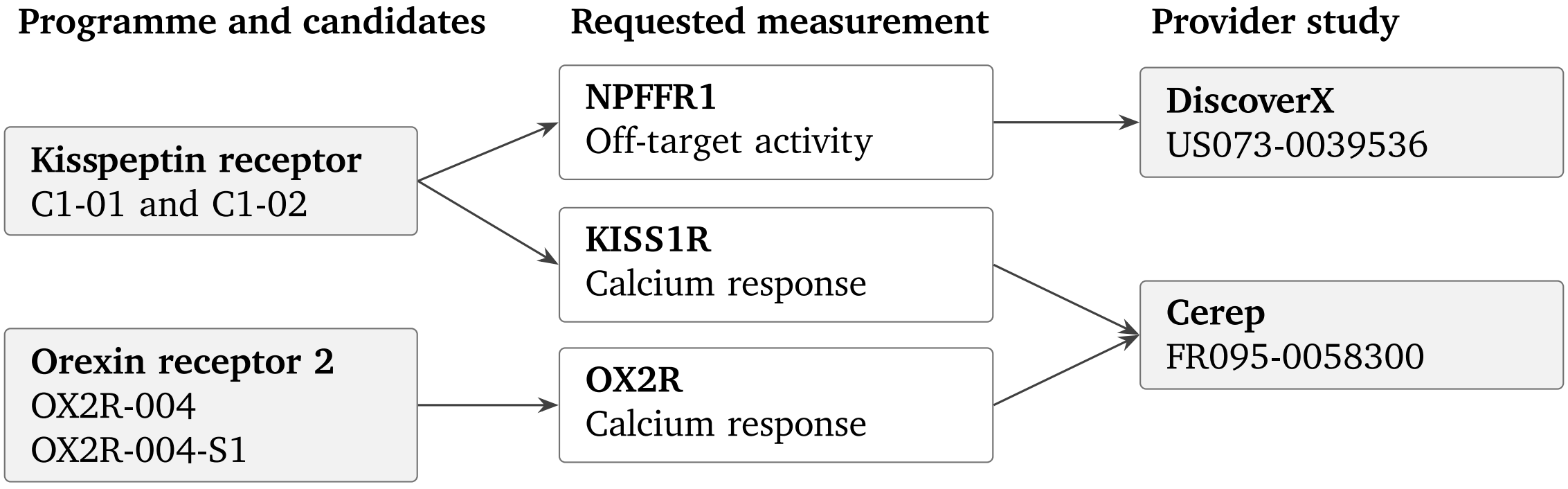

We placed one order for four peptides and three receptor assays. Villapharma in Murcia synthesized the peptides under supplier codes 1001--1004 (Appendix~\ref{app:assays}). Cerep in France placed both on-target assays under a single study number, FR095-0058300. DiscoverX in Fremont assigned a second number, US073-0039536, to the off-target NPFFR1 assay. The kisspeptin programme therefore spanned two provider studies, and the Cerep study served both programmes (Figure~\ref{fig:study}).

The order specified six tests. Using the purchase number alone paired all four candidates with all three endpoints ($4\times3=12$), adding six tests we had never requested. Using study numbers alone gave ten pairs. The Cerep study number yielded eight possible pairs (four candidates and two endpoints), and the DiscoverX number yielded two (two candidates and one endpoint). For example, the Cerep study number links C1-01 to the study that included the OX2R assay, even though the brief specifies KISS1R as its on-target assay. Only the explicit candidate--endpoint assignments recovered exactly the six requested tests. The four extra pairs arose when we joined the records by study number. Neither laboratory reported testing those pairs.

Those six tests could address nine of the eleven candidate-level criteria. The order covered two of three criteria for C1-01, three of four for C1-02 and both criteria for each orexin candidate. For both kisspeptin analogues the order lacked a plasma half-life measurement. Although only C1-02 had a numerical selectivity threshold, measuring C1-01 at NPFFR1 allowed us to compare the two analogues at that receptor.

The providers' itemised prices are confidential. The correspondence documents payment acknowledgments, but the available records disagree on the payment dates. Without invoices matched to bank transfers, we could establish neither the exact settlement dates nor a marginal cost per candidate. The campaign had no comparator for estimating savings attributable to PeptAI.

\subsection{Sample preparation and confirmation of batch identity}

The handling instruction for the kisspeptin analogues relied on the more favourable of two solubility predictions. Villapharma described the material as sparingly soluble, and Cerep could not prepare it as instructed. Testing resumed after the lead approved a different solvent (9--10 November) and Cerep received replacement material from the retained batch (by 16 November). The failed preparation showed that the original handling instruction was unsuitable, although it yielded no measurement of equilibrium solubility against which to compare the predictions.

DiscoverX had received the peptides when its staff asked for the corresponding certificates of analysis. The scientific lead identified all four certificates and offered copies (12 November). DiscoverX marked the study active (17 November). The correspondence index contains no acknowledgment of receipt of those certificates. Appendix~\ref{app:assays} lists the certificate number for each peptide.

\subsection{Which campaign records reached the project data rooms?}

We identified 44 files across five Onchain Labs and attributed 18 of them to this campaign. In Lab~65, seven files had 14 versions between 4 August and 10 September. On 18 November a project representative used the project's signing wallet to file 11 documents in Lab~234, including the experiment brief. Lab~234 is a nested Lab, held by the project's own Peptai Lab account rather than by a wallet, so its ownership resolves through that Lab to the project's multisignature wallet. The other 26 files concerned separate computational work or public programme overviews. The Base registry linked Lab~65 to its data room on 4 August and Lab~234 to its room on 18 November. Every record in these Labs was written by a PeptAI wallet or a PeptAI agent. No provider filed a document directly, and the project filed the documents it received. The November filing dates the project's copy of the brief. Establishing which version the lead approved before the September order requires a record of that approval.

\subsection{Functional activity at the intended receptors and NPFFR1}\label{sec:primary}

Both kisspeptin analogues activated human KISS1R in the Cerep calcium assay, each with an EC$_{50}$ of 11~nM. For C1-01, the fitted curve had a Hill slope of 0.8 and reached 98\% of the response to 0.5~$\mu$M kisspeptin-10 (Metastin 45--54). For C1-02, the slope was 0.9 and the maximum was 90\% of the same reference response. The reference agonist's own EC$_{50}$ was 1.4~nM in the same experiment \citep[pp.~8--9]{cerep2026}. Both analogues were therefore about eightfold less potent than kisspeptin-10 ($11/1.4\approx7.9$). Both qualified as functional hits at KISS1R because their EC$_{50}$ values were below 100~nM and their fitted maxima reached at least 80\% of the reference response (Table~\ref{tab:criteria}).

Neither OX2R-004 nor OX2R-004-S1 produced detectable agonism at human OX2R across ten concentrations from 0.508~nM to 10~$\mu$M. Across both candidates, all 20 mean responses lay between $-0.9\%$ and $0.0\%$ of the control agonist response. Cerep could not calculate an EC$_{50}$ for either candidate. The concurrent orexin-B control gave an EC$_{50}$ of 13~nM, and Cerep accepted the experiment under its validation procedure \citep[pp.~6, 9]{cerep2026}. Since neither candidate met the functional criteria, the programme's rule called for a return to peptide design. Appendix~\ref{app:rules} gives the mean response at each concentration.

Both kisspeptin analogues also activated human NPFFR1 in the DiscoverX cAMP assay. The fitted EC$_{50}$ values were 4.15~$\mu$M for C1-01 and 4.17~$\mu$M for C1-02. The human RFRP-3 reference agonist had an EC$_{50}$ of 5.8~nM. At 1.1~$\mu$M, C1-01 and C1-02 produced approximately 4\% and 1\% of the control response, respectively. At 3.3~$\mu$M the responses reached approximately 17\% and 13\%, and at 10~$\mu$M they reached 94\% and 89\% \citep[pp.~6--7]{discoverx2026}.

For both analogues, the responses at 3.3 and 10~$\mu$M bracketed 50\% of the control response. These concentrations are roughly 300 and 900 times the KISS1R EC$_{50}$. Only the highest concentration approached the control maximum. The fitted Hill slopes were steep (6.1 for C1-01 and 5.5 for C1-02), and the duplicate wells at each concentration came from a single experiment. The data establish agonist activity but leave the plateau and maximal efficacy uncertain. The fitted NPFFR1 EC$_{50}$ was about 380 times the KISS1R EC$_{50}$ of 11~nM for each analogue (Table~\ref{tab:assay-outcomes}). C1-02 thus met its prespecified requirement of more than 50-fold selectivity as well as its KISS1R potency and maximal-response criteria. C1-01 had no prespecified selectivity threshold. Before either analogue can advance, it must also show a plasma half-life above 30~min. We plan to measure plasma half-life for both in a subsequent study.

\begin{table}[tbp]
\centering\small
\caption{Functional results for the two kisspeptin analogues. For each analogue, functional selectivity is the ratio of the fitted EC$_{50}$ at NPFFR1 to that at KISS1R.}\label{tab:assay-outcomes}
\begin{tabularx}{\columnwidth}{@{}Yrr@{}}
\toprule
Measurement & C1-01 & C1-02\\
\midrule
KISS1R EC$_{50}$ (nM) & 11 & 11\\
KISS1R maximum (\% of reference) & 98 & 90\\
NPFFR1 EC$_{50}$ ($\mu$M) & 4.15 & 4.17\\
NPFFR1/KISS1R ratio & $\approx$380 & $\approx$380\\
Plasma half-life & \multicolumn{2}{c}{Unmeasured}\\
\bottomrule
\end{tabularx}
\end{table}

\section{Discussion}

PeptAI connects agent proposals, scientific approval and a shared project record. In the kisspeptin programme, a receptor-specific agent flagged possible off-target activity, the scientific lead included a second receptor in the assay order, and two laboratories supplied the measurements needed to evaluate selectivity. The scientific and technical records answer different questions about that result. The screening assessment explains why we tested C1-02 at NPFFR1, and the experimental brief identifies the assays ordered for each analogue. The Base registry identifies the project's data room, where the filed brief has a version history. Together, these records let us match the two laboratories' measurements to the intended comparison. We did not test how accurately an independent team could recover those assignments.

\subsection{What did the review of the proposed OX2R study establish?}

Review of the proposed OX2R scoring study exposed a flaw in the choice of controls (Section~\ref{sec:reviews}). The reviewing agent identified a way to pass the test using only the positions chosen for the negative controls. A passing score would therefore have said little about whether modelling the receptor added useful information. Related problems arise when similarities between training and test compounds reward memorization in virtual screening \citep{wallach2018}, or when information used to construct a test also enters the evaluation \citep{kapoor2023}. Because the flaw was apparent in the proposed controls, the scientific lead could act before committing resources. A count of completed experiments would miss that decision.

The review raised two objections with different outcomes. The concern about control selection held up. The reviewer withdrew its second objection after a check of the computing service's interface confirmed that the service could use the specified structural template. Assigning generation and review to different agents, as in Co-Scientist \citep{ref08}, creates an opportunity to challenge a proposal. Consulting a tool, as in ReAct \citep{ref02}, gives the reviewer another source of evidence. Neither step makes the reviewing agent independent. Experiments on language-model explanations have shown how a plausible written rationale can misrepresent the basis of an answer \citep{ref46}. The proposal and review document which objection led to a decision, but they do not establish how either model generated its answer.

The campaign had no unaided review of the same proposal, so it cannot establish whether the second agent identified a flaw that a scientist alone would have missed. We selected this case because the dated proposal and review document how the choice of controls affected the decision. We did not evaluate the full set of proposals or compare approvals and rejections with an independent assessment. In human--AI experiments, \citet{bansal2021} found that explanations increased acceptance of both correct and incorrect recommendations. A prospective test could give independent scientists the same proposals and source material, with or without the agent's critique, before revealing the historical decisions. Such a test should count sound proposals rejected as well as flawed ones caught. We cannot estimate time or money saved from this one decision.

\subsection{How should a failed screen affect the choice of assay?}

We kept C1-02 in the campaign because the failed selectivity check gave us a specific prediction to test at NPFFR1. Including C1-01 in the same assay let us compare the two analogues at that receptor. Experiments reported before the campaign had already implicated NPFF receptors in kisspeptin pharmacology \citep{ref43}. A scientist could therefore have ordered the same assay from the literature alone. The records show why the assay belonged in the brief, but cannot isolate the agent's influence on that choice.

Neither orexin candidate activated OX2R under the conditions tested. The assay could not distinguish a peptide that failed to bind from one that bound without activating the receptor. Both agonist-bound structures and high-affinity antagonists are known for this receptor \citep{ref37,ref54}. For OX2R-004-S1, the folding software assessed a substitute for the synthesized compound. HELM, a notation for describing modified peptides, can specify their building blocks and connections \citep{ref42}. Recording both structures in such a notation would show precisely what the software omitted. It would not give the software the ability to model the missing chemistry. GPCR benchmarks also show the limits of relying on agreement with a known binding geometry \citep{ref27,ref28}. Functional assays, as used in \citet{ref31}, test whether a physical candidate elicits a response.

The NPFFR1 ratio compares two assay formats (see Section~\ref{sec:primary}). Cerep measured calcium mobilization at KISS1R and DiscoverX measured a cAMP response at NPFFR1. Receptor expression, coupling efficiency and signal amplification can change apparent potency and maximal response \citep{ref44,kenakin2012}. The sites also used different solvent and carrier conditions. \citet{kristensen2015} observed adsorption of other peptides to glass and plastic. Neither site reported measuring such losses for these analogues. The ratio therefore describes functional selectivity under the conditions tested. Duplicate wells give no estimate of variation between independent experiments \citep{lazic2018}.

The off-target assay addressed the selectivity concern. Plasma half-life remains unmeasured for both analogues because the order did not include a stability assay. We did not compare the cost of ordering both assays with the cost of the selectivity assay alone.

\subsection{What information is lost between a purchase and an assay?}

Cerep used one study number for both receptor assays, so that number alone cannot identify the intended receptor for C1-01. Once a database keeps only a list of candidates and a separate list of endpoints for a study, joining the lists can introduce pairs that never occurred \citep{rissanen1977}. ISA can record a sample and its assay together \citep{johnson2021}. Aquarium can link the sample to an operation and its instructions \citep{vrana2021}. Either approach could preserve the six requested pairs in a conventional database. The challenge is to preserve the original pairing when the laboratory groups its work by study and the scientist later assesses it by receptor.

Even a correct sample--assay assignment would have left two questions open. At Cerep, what evidence supported the original handling instruction? At DiscoverX, had the laboratory received the certificate for that batch? The PROV standard can distinguish a document from the activity that generated or used it \citep{ref14}. Workflow Run RO-Crate, Pegasus and Whole Tale can describe the inputs, software and environment needed to repeat a calculation \citep{ref15,ref11,ref12}. Repeating the solubility prediction, however, could reproduce the very instruction that failed when the laboratory tried to dissolve the material. Similarly, a stored certificate identifies a document, while acknowledgment by the receiving laboratory establishes receipt. In the DiscoverX study, the index documents the offer to send copies but leaves receipt of the certificates uncertain.

\subsection{What does an Onchain Lab contribute?}

An Onchain Lab gives collaborators a stable project account and a registered link to its data room even if control of the account changes \citep{lee2026onchainlabs}. In this campaign Base held a verified link from each Lab to its data room, which held the document versions. The early filing service could accept an author address supplied by the caller. Molecule closed that path in September 2026, and the platform now derives the author from the authenticated caller. For records filed before that change, a reader therefore cannot use the address alone to identify the scientist who approved a brief. Permission to file a document and authority to order an experiment are separate responsibilities. The principle of least privilege calls for granting only the permissions a task requires \citep{ref49}. OCL applies that principle to data-room access through separate roles for reading, writing and administration \citep[Section~7]{lee2026onchainlabs}.

Payment raises a similar question about what an identifier can establish. The service described by \citet{ref17} links a payment to the computational job it executes. In PeptAI's separate SubSeq demonstration, two confirmed transfers of equal amounts carried no provider job numbers. The receipts alone could not show which work each payment covered. That route was a proof of concept, and linking each payment to the files it produced is part of the production design. The laboratory campaign used bank transfers and provides no comparative evidence on payment performance.

On the basis of this campaign, we propose a change to the experimental brief. For each candidate, a versioned order could link its chemical description and intended assay to the approval, the provider's acceptance, the batch and the returned data. For C1-02, the order would link to both the Cerep and DiscoverX studies and show that the plasma half-life measurement was still outstanding. A revised solvent instruction could identify the batch it applied to while preserving the original instruction and September approval. The proposed links would connect records that the project's Onchain Labs already held, including briefs and provider documents.

The proposed links could be tested by asking independent reviewers to recover the intended assays, the approved handling instruction and any unresolved decisions from the same documents, with and without those links. A separate comparison could test the contribution of the distributed ledger. Reviewers would receive the same versioned records, candidate identifiers and access permissions through either an Onchain Lab or a conventional project database. The outcomes would be the accuracy and time needed to recover an approved brief and its assay assignments. To assess the scientific contribution of agent review, independent teams could choose experiments from the same candidate set and budget, with or without agent proposals and critiques. Recording decisions in advance would allow both groups to be judged on whether their experiments resolved the questions they set out to answer.

\section{Conclusion}

In PeptAI, receptor-specific agents propose studies, other agents can challenge their design, and the scientific lead decides which experiments to commission. In the first campaign, we set aside an orexin calculation with uninformative controls and commissioned an assay to test a prediction of off-target activity. Both kisspeptin analogues met the KISS1R functional criteria, and C1-02 met its selectivity requirement at NPFFR1. Before either analogue can advance, its plasma half-life must exceed 30~min. The project account on Base provided a stable link to the data room. The brief filed there specified which peptide each laboratory was asked to test.

This campaign demonstrates a feasible way to connect agent-assisted experimental design, human judgment and a versioned record of laboratory work. Independent campaigns can now test whether agent review improves the choice of experiments. A comparison with a conventional versioned database can test whether the ledger-linked record helps other scientists establish what was approved and measured.

\section*{Data and software availability}

Table~\ref{tab:gates} gives the screening assessments for the four candidates. Table~\ref{tab:assay-outcomes} gives the measured potency at KISS1R and NPFFR1 for each kisspeptin analogue. Table~\ref{tab:response} gives the mean response at each concentration tested in the KISS1R and OX2R assays. The \href{https://www.desci.global/labs/peptai}{PeptAI Onchain Lab} provides access to selected scientific data and project records, including the experiment brief, subject to the Lab's access permissions. Readers may request the analysis code and further information from the authors.

\section*{Funding and competing interests}

Molecule AG funded the experimental campaign. All authors conducted this research as part of their regular employment at Molecule AG and received no additional fees or payments for this work. Rafael Rolli holds PeptAI tokens.

\section*{Use of generative AI}

PeptAI agents proposed and reviewed scientific work as described in the campaign. ChatGPT and Codex also assisted with the literature search, manuscript editing, figure preparation and typesetting.

\begingroup
\setlength{\bibsep}{1.5pt}
\bibliography{references}

@article{ref03,
  author = {Swanson, K. and Wu, W. and Bulaong, N. L. and Pak, J. E. and Zou, J.},
  year = {2025},
  title = {The {Virtual Lab} of {AI} agents designs new {SARS-CoV-2} nanobodies},
  journal = {Nature},
  volume = {646},
  pages = {716--723},
  doi = {10.1038/s41586-025-09442-9},
  number = {8085},
}

@article{ref04,
  author = {Boiko, D. A. and MacKnight, R. and Kline, B. and Gomes, G.},
  year = {2023},
  title = {Autonomous chemical research with large language models},
  journal = {Nature},
  volume = {624},
  pages = {570--578},
  doi = {10.1038/s41586-023-06792-0},
  number = {7992},
}

@article{ref15,
  author = {Leo, Simone and
    Crusoe, Michael R. and
    Rodr{\'{i}}guez-Navas, Laura and
    Sirvent, Ra{\"{u}}l and
    Kanitz, Alexander and
    De Geest, Paul and
    Wittner, Rudolf and
    Pireddu, Luca and
    Garijo, Daniel and
    Fern{\'{a}}ndez, Jos{\'{e}} M. and
    Colonnelli, Iacopo and
    Gallo, Matej and
    Ohta, Tazro and
    Suetake, Hirotaka and
    Capella-Gutierrez, Salvador and
    de Wit, Renske and
    Kinoshita, Bruno P. and
    Soiland-Reyes, Stian},
  year = {2024},
  title = {Recording provenance of workflow runs with {RO-Crate}},
  journal = {PLOS ONE},
  volume = {19},
  pages = {e0309210},
  doi = {10.1371/journal.pone.0309210},
  number = {9},
}

@article{ref27,
  author = {Hoegen Dijkhof, L. R. and Rönkkö, T. K. E. and von Vegesack, H. C. and Lenzing, J. and Hauser, A. S.},
  year = {2025},
  title = {Deep learning in {GPCR} drug discovery: benchmarking the path to accurate peptide binding},
  journal = {Briefings in Bioinformatics},
  volume = {26},
  pages = {bbaf186},
  doi = {10.1093/bib/bbaf186},
  number = {2},
}

@article{ref31,
  author = {Xue, Yang and
    Wang, Hong and
    Li, Jun and
    Hu, Jianguo and
    Chen, Zhiyuan and
    Zheng, Zhi and
    Liu, Lihang and
    Zhu, Kunrui and
    He, Jingzhou and
    Gong, Huanzhang and
    Li, Xiangqun and
    Zhang, Xiaonan and
    Fang, Xiaomin},
  year = {2025},
  title = {State-specific peptide design targeting {G} protein-coupled receptors},
  journal = {Journal of Chemical Information and Modeling},
  volume = {65},
  pages = {11425--11438},
  doi = {10.1021/acs.jcim.5c00884},
  number = {20},
}

@article{ref37,
  author = {Hong, Chuan and
    Byrne, Noel J. and
    Zamlynny, Beata and
    Tummala, Srivanya and
    Xiao, Li and
    Shipman, Jennifer M. and
    Partridge, Andrea T. and
    Minnick, Christina and
    Breslin, Michael J. and
    Rudd, Michael T. and
    Stachel, Shawn J. and
    Rada, Vanessa L. and
    Kern, Jeffrey C. and
    Armacost, Kira A. and
    Hollingsworth, Scott A. and
    O'Brien, Julie A. and
    Hall, Dawn L. and
    McDonald, Terrence P. and
    Strickland, Corey and
    Brooun, Alexei and
    Soisson, Stephen M. and
    Hollenstein, Kaspar},
  year = {2021},
  title = {Structures of active-state orexin receptor 2 rationalize peptide and small-molecule agonist recognition and receptor activation},
  journal = {Nature Communications},
  volume = {12},
  pages = {815},
  doi = {10.1038/s41467-021-21087-6},
  number = {1},
}

@article{ref43,
  author = {Oishi, Shinya and
    Misu, Ryosuke and
    Tomita, Kenji and
    Setsuda, Shohei and
    Masuda, Ryo and
    Ohno, Hiroaki and
    Naniwa, Yousuke and
    Ieda, Nahoko and
    Inoue, Naoko and
    Ohkura, Satoshi and
    Uenoyama, Yoshihisa and
    Tsukamura, Hiroko and
    Maeda, Kei-ichiro and
    Hirasawa, Akira and
    Tsujimoto, Gozoh and
    Fujii, Nobutaka},
  year = {2011},
  title = {Activation of neuropeptide {FF} receptors by kisspeptin receptor ligands},
  journal = {ACS Medicinal Chemistry Letters},
  volume = {2},
  pages = {53--57},
  doi = {10.1021/ml1002053},
  number = {1},
}

@article{vrana2021,
  author = {Vrana, Justin and
    de Lange, Orlando and
    Yang, Yaoyu and
    Newman, Garrett and
    Saleem, Ayesha and
    Miller, Abraham and
    Cordray, Cameron and
    Halabiya, Samer and
    Parks, Michelle and
    Lopez, Eriberto and
    Goldberg, Sarah and
    Keller, Benjamin and
    Strickland, Devin and
    Klavins, Eric},
  title = {Aquarium: open-source laboratory software for design, execution and data management},
  journal = {Synthetic Biology}, volume = {6}, pages = {ysab006}, year = {2021},
  doi = {10.1093/synbio/ysab006},
  number = {1},
}

@misc{lee2026,
  author = {Lee, Phill}, year = {2026},
  title = {{Molecule} protocol whitepaper},
  howpublished = {Molecule},
  url = {https://www.desci.global/blog/molecule-protocol-whitepaper},
  month = {12 August},
}

@misc{windle2023,
  author = {Windle, Jayden and
    Giang, Benny and
    Jang, Steve and
    Downs, Druzy and
    Huynh, Raymond and
    Lam, Alanah and
    Chung, Wilkins and
    Sullivan, Paul and
    Macmillan, Auryn and
    Schwarz, Jan-Felix and
    Bukov, Anton and
    Melnik, Mikhail and
    Weintraub, Josh and
    Montgomery, Rob and
    {vectorized} and
    Mart{\'{i}}nez, V{\'{i}}ctor and
    Pajares, Adri{\'{a}}n},
  title = {{ERC-6551}: non-fungible token bound accounts}, year = {2023},
  howpublished = {Ethereum Improvement Proposals, ERC-6551},
  url = {https://eips.ethereum.org/EIPS/eip-6551},
  month = {23 February},
}

@article{ref08,
  author = {Gottweis, Juraj and
    Weng, Wei-Hung and
    Daryin, Alexander and
    Tu, Tao and
    Sirkovic, Petar and
    Myaskovsky, Artiom and
    Glowaty, Grzegorz and
    Weissenberger, Felix and
    Orlandi, Alessio and
    Popovici, Dan and
    Palepu, Anil and
    Rong, Keran and
    Tanno, Ryutaro and
    Saab, Khaled and
    Zhang, Fan and
    Blum, Jacob and
    Carroll, Andrew and
    Kulkarni, Kavita and
    Toma{\v{s}}ev, Nenad and
    Zverinski, Dina and
    Rendulic, Ivor and
    Vedadi, Elahe and
    Hasler, Florian and
    Rimanic, Luka and
    Boia, Marina and
    Budiselic, Ivan and
    Feinstein, Ben and
    Bellaiche, Mathias and
    Sheffer, Tom and
    Freyberg, Jan and
    Ratcliff, Jeremy and
    Bertolli, Ottavia and
    Chou, Katherine and
    Hassidim, Avinatan and
    Gokturk, Burak and
    Vahdat, Amin and
    Guan, Yuan and
    Dhillon, Vikram and
    Vaishnav, Eeshit Dhaval and
    Lee, Byron and
    Costa, Tiago R. D. and
    Penad{\'{e}}s, Jos{\'{e}} R. and
    Peltz, Gary and
    Matias, Yossi and
    Manyika, James and
    Hassabis, Demis and
    Xu, Yunhan and
    Kohli, Pushmeet and
    Pawlosky, Annalisa and
    Karthikesalingam, Alan and
    Natarajan, Vivek},
  year = {2026},
  title = {Accelerating scientific discovery with {Co-Scientist}},
  journal = {Nature},
  volume = {655},
  pages = {487--496},
  doi = {10.1038/s41586-026-10644-y},
  number = {8122},
}

@misc{biopeptai,
  author = {{PeptAI}},
  title = {{Peptai}},
  howpublished = {Bio Launchpad project listing},
  year = {n.d.},
  url = {https://app.bio.xyz/agents/peptai},
  note = {Accessed 3 December 2026},
}

@misc{launch,
  author = {{Bio Protocol}},
  title = {Introducing {PeptAI}: autonomous agents for peptide drug discovery},
  howpublished = {Project launch, Bio Protocol},
  year = {2026},
  url = {https://luma.com/peptai},
  month = {5 May},
}

@misc{workshop,
  author = {{Molecule}},
  title = {From prompt to peptide: designing {AI} workflows that keep the scientist in the loop},
  howpublished = {PeptAI workshop, Molecule},
  year = {2026},
  url = {https://www.desci.global/events/from-prompt-to-peptide-designing-ai-workflows-that-keep-the},
  month = {9 September},
}

@misc{berlintalk,
  author = {Rolli, Rafael},
  title = {From prompt to peptide: how {PepAI} closes the loop from {AI} design to wet lab},
  howpublished = {Conference presentation, DeSci Berlin. Video published by Bio Protocol},
  year = {2026},
  url = {https://www.youtube.com/watch?v=yiAfsr6SBEA},
  month = {28 June},
}

@article{johnson2021,
  author = {Johnson, David and
    Batista, Dominique and
    Cochrane, Keeva and
    Davey, Robert P and
    Etuk, Anthony and
    Gonzalez-Beltran, Alejandra and
    Haug, Kenneth and
    Izzo, Massimiliano and
    Larralde, Martin and
    Lawson, Thomas N and
    Minotto, Alice and
    Moreno, Pablo and
    Nainala, Venkata Chandrasekhar and
    O'Donovan, Claire and
    Pireddu, Luca and
    Roger, Pierrick and
    Shaw, Felix and
    Steinbeck, Christoph and
    Weber, Ralf J M and
    Sansone, Susanna-Assunta and
    Rocca-Serra, Philippe},
  title = {{ISA API}: an open platform for interoperable life science experimental metadata},
  journal = {GigaScience}, volume = {10}, pages = {giab060}, year = {2021},
  doi = {10.1093/gigascience/giab060},
  number = {9},
}

@inproceedings{ref02,
  author = {Yao, Shunyu and
    Zhao, Jeffrey and
    Yu, Dian and
    Du, Nan and
    Shafran, Izhak and
    Narasimhan, Karthik and
    Cao, Yuan},
  year = {2023},
  title = {{ReAct}: synergizing reasoning and acting in language models},
  url = {https://openreview.net/forum?id=WE_vluYUL-X},
  booktitle = {The Eleventh International Conference on Learning Representations},
}

@article{ref11,
  author = {Deelman, Ewa and
    Vahi, Karan and
    Juve, Gideon and
    Rynge, Mats and
    Callaghan, Scott and
    Maechling, Philip J. and
    Mayani, Rajiv and
    Chen, Weiwei and
    Ferreira da Silva, Rafael and
    Livny, Miron and
    Wenger, Kent},
  year = {2015},
  title = {{Pegasus}, a workflow management system for science automation},
  journal = {Future Generation Computer Systems},
  volume = {46},
  pages = {17--35},
  doi = {10.1016/j.future.2014.10.008},
}

@article{ref12,
  author = {Brinckman, Adam and
    Chard, Kyle and
    Gaffney, Niall and
    Hategan, Mihael and
    Jones, Matthew B. and
    Kowalik, Kacper and
    Kulasekaran, Sivakumar and
    Lud{\"{a}}scher, Bertram and
    Mecum, Bryce D. and
    Nabrzyski, Jarek and
    Stodden, Victoria and
    Taylor, Ian J. and
    Turk, Matthew J. and
    Turner, Kandace},
  year = {2019},
  title = {Computing environments for reproducibility: capturing the ``{Whole Tale}''},
  journal = {Future Generation Computer Systems},
  volume = {94},
  pages = {854--867},
  doi = {10.1016/j.future.2017.12.029},
}

@misc{ref14,
  author = {Moreau, L. and Missier, P.},
  year = {2013},
  title = {{PROV-DM}: the {PROV} data model},
  howpublished = {W3C Recommendation},
  url = {https://www.w3.org/TR/2013/REC-prov-dm-20130430/},
  note = {Editors},
  month = {30 April},
}

@article{ref17,
  author = {Alimoğlu, A. and Özturan, C.},
  year = {2024},
  title = {An autonomous blockchain-based workflow execution broker for e-science},
  journal = {Cluster Computing},
  volume = {27},
  pages = {10235--10244},
  doi = {10.1007/s10586-024-04534-z},
  number = {8},
}

@article{ref25,
  author = {Abramson, Josh and
    Adler, Jonas and
    Dunger, Jack and
    Evans, Richard and
    Green, Tim and
    Pritzel, Alexander and
    Ronneberger, Olaf and
    Willmore, Lindsay and
    Ballard, Andrew J. and
    Bambrick, Joshua and
    Bodenstein, Sebastian W. and
    Evans, David A. and
    Hung, Chia-Chun and
    O'Neill, Michael and
    Reiman, David and
    Tunyasuvunakool, Kathryn and
    Wu, Zachary and
    {\v{Z}}emgulyt{\.{e}}, Akvil{\.{e}} and
    Arvaniti, Eirini and
    Beattie, Charles and
    Bertolli, Ottavia and
    Bridgland, Alex and
    Cherepanov, Alexey and
    Congreve, Miles and
    Cowen-Rivers, Alexander I. and
    Cowie, Andrew and
    Figurnov, Michael and
    Fuchs, Fabian B. and
    Gladman, Hannah and
    Jain, Rishub and
    Khan, Yousuf A. and
    Low, Caroline M. R. and
    Perlin, Kuba and
    Potapenko, Anna and
    Savy, Pascal and
    Singh, Sukhdeep and
    Stecula, Adrian and
    Thillaisundaram, Ashok and
    Tong, Catherine and
    Yakneen, Sergei and
    Zhong, Ellen D. and
    Zielinski, Michal and
    {\v{Z}}{\'{i}}dek, Augustin and
    Bapst, Victor and
    Kohli, Pushmeet and
    Jaderberg, Max and
    Hassabis, Demis and
    Jumper, John M.},
  year = {2024},
  title = {Accurate structure prediction of biomolecular interactions with {AlphaFold~3}},
  journal = {Nature},
  volume = {630},
  pages = {493--500},
  doi = {10.1038/s41586-024-07487-w},
  number = {8016},
}

@article{ref28,
  author = {Junker, H. and Schoeder, C. T.},
  year = {2026},
  title = {Assessment of generative de novo peptide design methods for {G} protein-coupled receptors},
  journal = {PLOS ONE},
  volume = {21},
  pages = {e0355549},
  doi = {10.1371/journal.pone.0355549},
  number = {8},
}

@article{ref35,
  author = {Wu, Zhangsong and
    Chen, Geng and
    Qiu, Chen and
    Yan, Xiaoyi and
    Xu, Lezhi and
    Jiang, Shirui and
    Xu, Jun and
    Han, Runyuan and
    Shi, Tingyi and
    Liu, Yiming and
    Gao, Wei and
    Wang, Qian and
    Li, Jiancheng and
    Ye, Fang and
    Pan, Xin and
    Zhang, Zhiyi and
    Ning, Peiruo and
    Zhang, Binghao and
    Chen, Jing and
    Du, Yang},
  year = {2024},
  title = {Structural basis for the ligand recognition and {G} protein subtype selectivity of kisspeptin receptor},
  journal = {Science Advances},
  volume = {10},
  pages = {eadn7771},
  doi = {10.1126/sciadv.adn7771},
  number = {33},
}

@article{ref42,
  author = {Zhang, T. and Li, H. and Xi, H. and Stanton, R. V. and Rotstein, S. H.},
  year = {2012},
  title = {{HELM}: a hierarchical notation language for complex biomolecule structure representation},
  journal = {Journal of Chemical Information and Modeling},
  volume = {52},
  pages = {2796--2806},
  doi = {10.1021/ci3001925},
  number = {10},
}

@article{ref44,
  author = {Black, James Whyte and
    Leff, P.},
  year = {1983},
  title = {Operational models of pharmacological agonism},
  journal = {Proceedings of the Royal Society of London. Series B, Biological Sciences},
  volume = {220},
  pages = {141--162},
  doi = {10.1098/rspb.1983.0093},
  number = {1219},
}

@inproceedings{ref46,
  author = {Turpin, Miles and
    Michael, Julian and
    Perez, Ethan and
    Bowman, Samuel R.},
  year = {2023},
  title = {Language models don't always say what they think: unfaithful explanations in chain-of-thought prompting},
  booktitle = {Advances in Neural Information Processing Systems},
  volume = {36},
  pages = {74952--74965},
  doi = {10.52202/075280-3275},
}

@article{ref49,
  author = {Saltzer, Jerome H. and
    Schroeder, Michael D.},
  year = {1975},
  title = {The protection of information in computer systems},
  journal = {Proceedings of the IEEE},
  volume = {63},
  pages = {1278--1308},
  doi = {10.1109/PROC.1975.9939},
  number = {9},
}

@article{ref54,
  author = {Malherbe, P and
    Borroni, E and
    Gobbi, L and
    Knust, H and
    Nettekoven, M and
    Pinard, E and
    Roche, O and
    Rogers-Evans, M and
    Wettstein, J G and
    Moreau, J-L},
  year = {2009},
  title = {Biochemical and behavioural characterization of {EMPA}, a novel high-affinity, selective antagonist for the {OX2} receptor},
  journal = {British Journal of Pharmacology},
  volume = {156},
  pages = {1326--1341},
  doi = {10.1111/j.1476-5381.2009.00127.x},
  number = {8},
}

@article{rissanen1977,
  author = {Rissanen, Jorma},
  title = {Independent components of relations},
  journal = {ACM Transactions on Database Systems}, volume = {2}, pages = {317--325}, year = {1977},
  doi = {10.1145/320576.320580},
  number = {4},
}

@article{runeson2009,
  author = {Runeson, Per and H{\"o}st, Martin},
  title = {Guidelines for conducting and reporting case study research in software engineering},
  journal = {Empirical Software Engineering}, volume = {14}, pages = {131--164}, year = {2009},
  doi = {10.1007/s10664-008-9102-8},
  number = {2},
}

@article{lee2026onchainlabs,
  author = {Lee, Phillip and Demidov, Vladimir and Meinert, Manuel and Karoui, Nour and Ploem, Tom and Sanmart{\'i}n, Mar{\'i}a and Weidener, Lukas and Noessler, Kevin},
  title = {{Onchain Labs}: a smart account primitive for human and {AI} agent research teams},
  year = {2026},
  eprint = {2612.02549},
  archivePrefix = {arXiv},
  primaryClass = {cs.CR},
  journal = {arXiv preprint 2612.02549 [cs.CR]},
  doi = {10.48550/arXiv.2612.02549},
}

@article{king2004,
  author = {King, Ross D. and Whelan, Kenneth E. and Jones, Ffion M. and Reiser, Philip G. K. and Bryant, Christopher H. and Muggleton, Stephen H. and Kell, Douglas B. and Oliver, Stephen G.},
  title = {Functional genomic hypothesis generation and experimentation by a robot scientist},
  journal = {Nature}, volume = {427}, pages = {247--252}, year = {2004},
  doi = {10.1038/nature02236},
  number = {6971},
}

@article{burger2020,
  author = {Burger, Benjamin and
    Maffettone, Phillip M. and
    Gusev, Vladimir V. and
    Aitchison, Catherine M. and
    Bai, Yang and
    Wang, Xiaoyan and
    Li, Xiaobo and
    Alston, Ben M. and
    Li, Buyi and
    Clowes, Rob and
    Rankin, Nicola and
    Harris, Brandon and
    Sprick, Reiner Sebastian and
    Cooper, Andrew I.},
  title = {A mobile robotic chemist},
  journal = {Nature}, volume = {583}, pages = {237--241}, year = {2020},
  doi = {10.1038/s41586-020-2442-2},
  number = {7815},
}

@article{wallach2018,
  author = {Wallach, Izhar and Heifets, Abraham},
  title = {Most ligand-based classification benchmarks reward memorization rather than generalization},
  journal = {Journal of Chemical Information and Modeling}, volume = {58}, pages = {916--932}, year = {2018},
  doi = {10.1021/acs.jcim.7b00403},
  number = {5},
}

@article{kapoor2023,
  author = {Kapoor, Sayash and Narayanan, Arvind},
  title = {Leakage and the reproducibility crisis in machine-learning-based science},
  journal = {Patterns}, volume = {4}, pages = {100804}, year = {2023},
  doi = {10.1016/j.patter.2023.100804},
  number = {9},
}

@article{lazic2018,
  author = {Lazic, Stanley E. and Clarke-Williams, Charlie J. and Munaf{\`o}, Marcus R.},
  title = {What exactly is {N} in cell culture and animal experiments?},
  journal = {PLOS Biology}, volume = {16}, pages = {e2005282}, year = {2018},
  doi = {10.1371/journal.pbio.2005282},
  number = {4},
}

@article{ref53,
  author = {Abbara, Ali and
    Eng, Pei Chia and
    Phylactou, Maria and
    Clarke, Sophie A. and
    Richardson, Rachel and
    Sykes, Charlene M. and
    Phumsatitpong, Chayarndorn and
    Mills, Edouard and
    Modi, Manish and
    Izzi-Engbeaya, Chioma and
    Papadopoulou, Debbie and
    Purugganan, Kate and
    Jayasena, Channa N. and
    Webber, Lisa and
    Salim, Rehan and
    Owen, Bryn and
    Bech, Paul and
    Comninos, Alexander N. and
    McArdle, Craig A. and
    Voliotis, Margaritis and
    Tsaneva-Atanasova, Krasimira and
    Moenter, Suzanne and
    Hanyaloglu, Aylin and
    Dhillo, Waljit S.},
  year = {2020},
  title = {Kisspeptin receptor agonist has therapeutic potential for female reproductive disorders},
  journal = {Journal of Clinical Investigation},
  volume = {130},
  pages = {6739--6753},
  doi = {10.1172/JCI139681},
  number = {12},
}

@article{deroux2003,
  author = {de Roux, Nicolas and Genin, Emmanuelle and Carel, Jean-Claude and Matsuda, Fumihiko and Chaussain, Jean-Louis and Milgrom, Edwin},
  title = {Hypogonadotropic hypogonadism due to loss of function of the {KiSS1}-derived peptide receptor {GPR54}},
  journal = {Proceedings of the National Academy of Sciences}, volume = {100}, pages = {10972--10976}, year = {2003},
  doi = {10.1073/pnas.1834399100},
  number = {19},
}

@article{lin1999,
  author = {Lin, Ling and
    Faraco, Juliette and
    Li, Robin and
    Kadotani, Hiroshi and
    Rogers, William and
    Lin, Xiaoyan and
    Qiu, Xiaohong and
    de Jong, Pieter J and
    Nishino, Seiji and
    Mignot, Emmanuel},
  title = {The sleep disorder canine narcolepsy is caused by a mutation in the hypocretin (orexin) receptor 2 gene},
  journal = {Cell}, volume = {98}, pages = {365--376}, year = {1999},
  doi = {10.1016/S0092-8674(00)81965-0},
  number = {3},
}

@misc{odfspec,
  author = {{Open Data Fabric}},
  title = {Metadata chain},
  year = {2026},
  url = {https://github.com/open-data-fabric/open-data-fabric/blob/v0.42.1/specs/datasets/metadata-chain.md},
  howpublished = {Open Data Fabric specification, version 0.42.1},
}

@article{ref39,
  author = {Rappas, Mathieu and
    Ali, Ammar A. E. and
    Bennett, Kirstie A. and
    Brown, Jason D. and
    Bucknell, Sarah J. and
    Congreve, Miles and
    Cooke, Robert M. and
    Cseke, Gabriella and
    de Graaf, Chris and
    Dor{\'{e}}, Andrew S. and
    Errey, James C. and
    Jazayeri, Ali and
    Marshall, Fiona H. and
    Mason, Jonathan S. and
    Mould, Richard and
    Patel, Jayesh C. and
    Tehan, Benjamin G. and
    Weir, Malcolm and
    Christopher, John A.},
  year = {2020},
  title = {Comparison of orexin 1 and orexin 2 ligand binding modes using {X}-ray crystallography and computational analysis},
  journal = {Journal of Medicinal Chemistry},
  volume = {63},
  pages = {1528--1543},
  doi = {10.1021/acs.jmedchem.9b01787},
  number = {4},
}

@article{ref41,
  author = {Yin, J. and Mobarec, J. C. and Kolb, P. and Rosenbaum, D. M.},
  year = {2015},
  title = {Crystal structure of the human {OX2} orexin receptor bound to the insomnia drug suvorexant},
  journal = {Nature},
  volume = {519},
  pages = {247--250},
  doi = {10.1038/nature14035},
  number = {7542},
}

@article{neer2001,
  author = {Neer, Robert M. and
    Arnaud, Claude D. and
    Zanchetta, Jose R. and
    Prince, Richard and
    Gaich, Gregory A. and
    Reginster, Jean-Yves and
    Hodsman, Anthony B. and
    Eriksen, Erik F. and
    Ish-Shalom, Sophia and
    Genant, Harry K. and
    Wang, Ouhong and
    Mitlak, Bruce H.},
  year = {2001},
  title = {Effect of parathyroid hormone (1-34) on fractures and bone mineral density in postmenopausal women with osteoporosis},
  journal = {New England Journal of Medicine},
  volume = {344},
  pages = {1434--1441},
  doi = {10.1056/nejm200105103441904},
  number = {19},
}

@article{sorli2017,
  author = {Sorli, Christopher and
    Harashima, Shin-ichi and
    Tsoukas, George M and
    Unger, Jeffrey and
    Karsb{\o}l, Julie Derving and
    Hansen, Thomas and
    Bain, Stephen C},
  year = {2017},
  title = {Efficacy and safety of once-weekly semaglutide monotherapy versus placebo in patients with type 2 diabetes ({SUSTAIN} 1): a double-blind, randomised, placebo-controlled, parallel-group, multinational, multicentre phase 3a trial},
  journal = {The Lancet Diabetes \& Endocrinology},
  volume = {5},
  pages = {251--260},
  doi = {10.1016/s2213-8587(17)30013-x},
  number = {4},
}

@article{wilding2021,
  author = {Wilding, John P. H. and
    Batterham, Rachel L. and
    Calanna, Salvatore and
    Davies, Melanie and
    Van Gaal, Luc F. and
    Lingvay, Ildiko and
    McGowan, Barbara M. and
    Rosenstock, Julio and
    Tran, Marie T. D. and
    Wadden, Thomas A. and
    Wharton, Sean and
    Yokote, Koutaro and
    Zeuthen, Niels and
    Kushner, Robert F.},
  year = {2021},
  title = {Once-weekly semaglutide in adults with overweight or obesity},
  journal = {New England Journal of Medicine},
  volume = {384},
  pages = {989--1002},
  doi = {10.1056/nejmoa2032183},
  note = {For the {STEP 1 Study Group}},
  number = {11},
}

@article{lau2015,
  author = {Lau, Jesper and
    Bloch, Paw and
    Sch{\"{a}}ffer, Lauge and
    Pettersson, Ingrid and
    Spetzler, Jane and
    Kofoed, Jacob and
    Madsen, Kjeld and
    Knudsen, Lotte Bjerre and
    McGuire, James and
    Steensgaard, Dorte Bjerre and
    Strauss, Holger Martin and
    Gram, Dorte X. and
    Knudsen, Sanne M{\o}ller and
    Nielsen, Flemming Seier and
    Thygesen, Peter and
    Reedtz-Runge, Steffen and
    Kruse, Thomas},
  year = {2015},
  title = {Discovery of the once-weekly glucagon-like peptide-1 ({GLP-1}) analogue semaglutide},
  journal = {Journal of Medicinal Chemistry},
  volume = {58},
  pages = {7370--7380},
  doi = {10.1021/acs.jmedchem.5b00726},
  number = {18},
}

@inproceedings{bansal2021,
  author = {Bansal, Gagan and
    Wu, Tongshuang and
    Zhou, Joyce and
    Fok, Raymond and
    Nushi, Besmira and
    Kamar, Ece and
    Ribeiro, Marco Tulio and
    Weld, Daniel S.},
  year = {2021},
  title = {Does the whole exceed its parts? {The} effect of {AI} explanations on complementary team performance},
  booktitle = {Proceedings of the 2021 CHI Conference on Human Factors in Computing Systems},
  pages = {1--16},
  doi = {10.1145/3411764.3445717},
}

@article{kenakin2012,
  author = {Kenakin, T. and Watson, C. and Muniz-Medina, V. and Christopoulos, A. and Novick, S.},
  year = {2012},
  title = {A simple method for quantifying functional selectivity and agonist bias},
  journal = {ACS Chemical Neuroscience},
  volume = {3},
  pages = {193--203},
  doi = {10.1021/cn200111m},
  number = {3},
}

@article{kristensen2015,
  author = {Kristensen, K. and Henriksen, J. R. and Andresen, T. L.},
  year = {2015},
  title = {Adsorption of cationic peptides to solid surfaces of glass and plastic},
  journal = {PLOS ONE},
  volume = {10},
  pages = {e0122419},
  doi = {10.1371/journal.pone.0122419},
  number = {5},
}

@article{ref52,
  author = {Nishizawa, Naoki and
    Takatsu, Yoshihiro and
    Kumano, Satoshi and
    Kiba, Atsushi and
    Ban, Junko and
    Tsutsumi, Shunichirou and
    Matsui, Hisanori and
    Matsumoto, Shin-ichi and
    Yamaguchi, Masashi and
    Ikeda, Yukihiro and
    Kusaka, Masami and
    Ohtaki, Tetsuya and
    Itoh, Fumio and
    Asami, Taiji},
  year = {2016},
  title = {Design and synthesis of an investigational nonapeptide {KISS1} receptor ({KISS1R}) agonist, {Ac-d-Tyr-Hydroxyproline (Hyp)-Asn-Thr-Phe-azaGly-Leu-Arg(Me)-Trp-NH2} ({TAK-448}), with highly potent testosterone-suppressive activity and excellent water solubility},
  journal = {Journal of Medicinal Chemistry},
  volume = {59},
  pages = {8804--8811},
  doi = {10.1021/acs.jmedchem.6b00379},
  number = {19},
}

@techreport{cerep2026,
  author = {{Eurofins Cerep}},
  title = {In vitro pharmacology: {Gq} cellular functional assays. {Study} of several compounds for agonist activity},
  institution = {Eurofins Cerep},
  type = {Final report},
  number = {FR095-0058300, study 100081197, version 1},
  year = {2026},
  note = {26 November. Confidential sponsor report.},
}

@techreport{discoverx2026,
  author = {{Eurofins DiscoverX}},
  title = {Study report: {gpcrSCAN}},
  institution = {Eurofins DiscoverX, LLC},
  type = {Order},
  number = {US073-0039536-O},
  year = {2026},
  note = {2 December. Confidential sponsor report},
}
\endgroup
\onecolumn
\appendix
\setcounter{table}{0}
\renewcommand{\thetable}{S\arabic{table}}
\renewcommand{\theHtable}{supp.\arabic{table}}
\section*{Scientific appendix}
\section{Receptor structures, candidate chemistry and reference ligands}\label{app:models}

The screening software used published receptor structures as references (Table~\ref{tab:structures}).

\begingroup\small
\captionof{table}{Receptor structures used in the computational screen. The four-character codes link to entries in the Protein Data Bank. Resolutions in angstroms refer to the deposited structures.}\label{tab:structures}
\begin{tabularx}{\linewidth}{@{}P{.21\linewidth}P{.28\linewidth}Y@{}}
\toprule
Human receptor & Experimental complex & Role in the campaign\\
\midrule
KISS1R (Q969F8) & \href{https://www.rcsb.org/structure/8XGO}{8XGO}, 2.68~\AA. TAK-448 and G$_q$ \citep{ref35}. & Agonist-bound reference for the kisspeptin programme.\\
OX2R (O43614) & \href{https://www.rcsb.org/structure/7L1U}{7L1U}, 3.20~\AA. Orexin-B and engineered mini-G$_{\rm sqi}$ \citep{ref37}. & Shows the active receptor bound to its native peptide, orexin-B.\\
OX1R and OX2R & \href{https://www.rcsb.org/structure/6TO7}{6TO7} (OX1R) \citep{ref39} and \href{https://www.rcsb.org/structure/4S0V}{4S0V} (OX2R) \citep{ref41}. Both contain suvorexant. & Used to compare orexin receptor subtypes and to examine antagonist-bound OX2R. The laboratory tested the orexin candidates only at OX2R (Table~\ref{tab:materials}).\\
\bottomrule
\end{tabularx}\par\endgroup

\subsection*{How the candidates in each pair differed}

Both kisspeptin-10 analogues contained D-tyrosine at position 1, a methylated arginine at position 9 and a C-terminal amide. C1-02 also had an acetylated N-terminus, threonine at position 5 and aza-glycine at position 7. Because several features changed together, comparing the two analogues cannot isolate the effect of a single substitution. In the orexin programme, OX2R-004 was the designed parent peptide, with a C-terminal amide. Native orexin-B served as the reference agonist. The variant OX2R-004-S1 combined N-terminal acetylation with changes in amino acid stereochemistry. The folding software used an unacetylated peptide with all residues in the L configuration. The inherited structural assessments in Table~\ref{tab:gates} therefore apply to the modelled proxy. Cerep tested the synthesized variant.

\subsection*{How much evidence did the reference panels supply?}

The KISS1R panel included two agonists with directly measured activity, kisspeptin-10 and kisspeptin-13. Both were closely related to the candidate peptides. We considered MVT-602 (TAK-448), a clinically studied agonist \citep{ref53}, but excluded it because we had classified it as lipidated. The published structure shows a nine-residue peptide with an N-terminal acetyl group and does not support that classification \citep{ref52}. A C-terminal fragment represented kisspeptin-54. We treated the panel's \emph{partial binder} label for CHEMBL374295 as unconfirmed. We proposed scrambled kisspeptin-10 as a negative control but did not measure its activity in this campaign.

The OX2R panel included peptide agonists, weak or inactive variants, a small-molecule agonist and the antagonist EMPA. EMPA binds to OX2R with high affinity and blocks its activation \citep{ref54}. Reproducing the scores for this panel would require the full compound list and the model settings. For stability, a single predictor supplied the estimates of protease cleavage for the parent and variant. A separate small-molecule model evaluated the parent peptide, but it predicted a different property and could not validate the cleavage estimate. Neither calculation measured plasma half-life.

\clearpage
\section{How the samples were identified and tested}\label{app:assays}

Villapharma assigned a supplier code to each peptide it made. Cerep and DiscoverX assigned study numbers to the work they performed. Table~\ref{tab:materials} links each candidate to its supplier code, its certificate of analysis (CoA) and the receptor assays requested. The provider correspondence index identifies the four batch certificates that Villapharma issued on 22 October. Certificate numbers alone cannot establish whether the receiving laboratories obtained copies.

\begingroup\small
\captionof{table}{The four synthesized peptides and their assigned assays. The last column gives the supplier's upper limit for net peptide content, the fraction of the material's mass attributable to peptide. The text below gives the chromatographic purity for comparison.}\label{tab:materials}
\begin{tabularx}{\linewidth}{@{}P{.21\linewidth}P{.12\linewidth}P{.12\linewidth}Y P{.17\linewidth}@{}}
\toprule
Candidate & Supplier code & CoA & Requested receptor endpoints & Maximum net peptide content\\
\midrule
C1-01 & 1001 & 80884 & KISS1R and NPFFR1 & 95\%\\
C1-02 & 1002 & 80885 & KISS1R and NPFFR1 & 100\%\\
OX2R-004 & 1003 & 80886 & OX2R & 85\%\\
OX2R-004-S1 & 1004 & 80887 & OX2R & 88\%\\
\bottomrule
\end{tabularx}\par\endgroup

The supplier used mass spectrometry to check identity and chromatography to assess purity. The campaign records give chromatographic purity above 95\% for all four candidates, including 98.3\% for OX2R-004-S1. Cerep's inventory lists 100.0 in the purity field for each compound and refers to the CoA for the batch number \citep[p.~6]{cerep2026}. The report does not explain the basis for those entries or whether Cerep corrected test concentrations for net peptide content.

\subsection*{Primary study FR095-0058300, Cerep}

Cerep used fluorimetry to measure changes in intracellular calcium in cells expressing each human receptor. The KISS1R and OX2R assays used rat basophilic leukaemia cells and 293-h cells, respectively. Cerep expressed the KISS1R response relative to 0.5~$\mu$M Metastin 45--54 (kisspeptin-10) and the OX2R response relative to 1~$\mu$M orexin-B. It also measured each reference compound across a range of concentrations to estimate its potency in the same experiment. The laboratory listed dimethyl sulfoxide (DMSO) stocks for C1-01 and C1-02 and phosphate-buffered saline stocks for the two OX2R compounds. The report gives no final solvent concentrations for the orexin assay \citep[pp.~6, 9, 11]{cerep2026}.

\subsection*{Off-target study US073-0039536, DiscoverX}

DiscoverX measured agonist activity at human NPFFR1 using a cAMP readout and human RFRP-3 as the reference agonist. The report lists fitted EC$_{50}$ values, Hill slopes and maximal responses for both analogues. Figure~2 of the report shows the duplicate measurements at each concentration \citep[pp.~4, 6--7]{discoverx2026}. The two sites used different solvents and carrier conditions for the kisspeptin assays, which limits the interpretation of the cross-assay potency ratio.

\clearpage
\section{Primary concentration--response data and selectivity interpretation}\label{app:rules}

Table~\ref{tab:response} gives the response to each peptide at each concentration. Cerep fitted the Hill equation to the mean of two technical replicates at each point. For C1-01 and C1-02, the fitted curves approached maxima of 98\% and 90\% of the reference response. The highest mean responses Cerep observed were 96.8\% and 90.1\%, respectively. The report gives no uncertainty intervals for the fitted maxima and no test of whether either maximum is equivalent to that of the reference agonist \citep[pp.~8, 12]{cerep2026}.

\begingroup\small
\captionof{table}{Calcium response to each peptide at its intended receptor. Each entry is Cerep's mean of two measurements, expressed as a percentage of the response to kisspeptin-10 for KISS1R or orexin-B for OX2R.}\label{tab:response}
\begin{tabular*}{\linewidth}{@{\extracolsep{\fill}}rrrrr@{}}
\toprule
& \multicolumn{2}{c}{KISS1R} & \multicolumn{2}{c}{OX2R}\\
\cmidrule(lr){2-3}\cmidrule(lr){4-5}
Concentration (nM) & C1-01 & C1-02 & OX2R-004 & OX2R-004-S1\\
\midrule
0.508 & $-0.8$ & $-1.0$ & $-0.6$ & $-0.5$\\
1.52 & $9.0$ & $6.8$ & $-0.1$ & $-0.1$\\
4.57 & $28.7$ & $22.7$ & $-0.2$ & $-0.2$\\
13.7 & $49.2$ & $48.2$ & $-0.2$ & $-0.5$\\
41.2 & $71.7$ & $65.2$ & $-0.5$ & $-0.1$\\
123 & $84.5$ & $79.6$ & $-0.8$ & $-0.9$\\
370 & $96.8$ & $88.4$ & $-0.7$ & $0.0$\\
1110 & $96.2$ & $90.1$ & $-0.8$ & $-0.1$\\
3330 & $96.8$ & $87.2$ & $-0.2$ & $-0.2$\\
10000 & $95.9$ & $88.4$ & $-0.3$ & $-0.3$\\
\bottomrule
\end{tabular*}\par\endgroup

At the highest concentration tested (10~$\mu$M), both orexin candidates gave a mean response of $-0.3\%$ of the orexin-B control. Cerep reported an EC$_{50}$ as noncalculable when the response at the highest validated concentration was below 25\% of control \citep[p.~9]{cerep2026}. This assay measured OX2R activation. Determining binding affinity or antagonist activity would require separate measurements.

\subsection*{How the two assays establish functional selectivity}

C1-02 had to meet a prespecified selectivity requirement of more than 50-fold. Given the measured KISS1R EC$_{50}$ of 11~nM, its NPFFR1 EC$_{50}$ therefore had to exceed 550~nM. The fitted NPFFR1 EC$_{50}$ was 4.17~$\mu$M (4,170~nM), giving a ratio of about 380. C1-01 also had a KISS1R EC$_{50}$ of 11~nM and gave a similar ratio (4,150/11). For both analogues the tested concentrations on either side of 50\% of the NPFFR1 control response were 3.3 and 10~$\mu$M \citep[p.~7]{discoverx2026}. Dividing those concentrations by 11~nM gives roughly 300- to 900-fold. This interval describes the spacing of the measurements around half of the reference response. The EC$_{50}$ estimates come from the fitted curves. The study provided no confidence intervals for potency or selectivity.

\end{document}